\documentclass[journal]{IEEEtran}
\usepackage[utf8]{inputenc}
\usepackage[T1]{fontenc}
\usepackage{amsmath,amssymb,amsthm}
\usepackage{graphicx}
\usepackage{booktabs}
\usepackage{multirow}
\usepackage{xcolor}
\usepackage{tikz}
\usetikzlibrary{arrows.meta,positioning,fit,calc,backgrounds}
\usepackage[hidelinks]{hyperref}
\usepackage{cite}

\graphicspath{{figs/}{../figures/}}
\newtheorem{proposition}{Proposition}

\newcommand{\NOne}{N-1}
\newcommand{\Phis}{\Phi}
\newcommand{\Risk}{R}
\newcommand{\areas}{\mathcal{A}}
\newcommand{\cont}{\mathcal{C}}

\newcommand{\tlf}{\mathrm{TLF}}
\definecolor{sblue}{HTML}{257de0}
\definecolor{sorange}{HTML}{f47230}
\definecolor{saqua}{HTML}{00b894}
\definecolor{syellow}{HTML}{f2a600}
\definecolor{muted}{HTML}{666666}

\newtheorem{theorem}{Theorem}
\newtheorem{lemma}{Lemma}
\newtheorem{corollary}{Corollary}

\begin{document}
\title{Scaling N-1 Topology Control by Area\\ Decomposition with a Bounded Interaction}
\author{Beno\^it~Jeanson
}

\maketitle
\begin{abstract}
Line openings and bus splits are the cheapest remedy for \NOne\ overloads, but their combinations
grow too fast for exact methods, and heuristics that scale give no guarantee on what they discard.
We show that this combinatorics has an exploitable structure. Every opening, split or outage is a
rank-one change of the network; partitioning the grid into \emph{areas}, we prove that the effects of
actions taken in different areas superpose, up to an interaction term with a computable certificate:
whenever the spectral radius of a small cross-area coupling matrix is below one, a componentwise bound
on the interaction follows. On IEEE~118 and PEGASE~1354 the certificate held in every random combination,
up to 32 areas acting at once, and for all but three of 4\,212 outages of three states returned by the
search, the exceptions being near-islandings; the bound was never violated. The theorem then drives a
decomposed search. Each area explores its own actions on a small view, exact in DC and frozen-Jacobian
in AC; a coordinator combines the variants of several areas at once by adding their effects; and the
bound, applied to each (candidate, contingency) pair, tells which pairs need no solve. On PEGASE~1354
in AC with bus splits, this settles 89\% of the pairs by addition and reaches the same overload as the
search without it 2.6 to 4.7 times faster; on IEEE~118 it makes 31 of 34 decompositions secure
instead of 24, with half the work. In DC, the method reaches the best known \NOne\ topology of IEEE~118
1\,100 times faster than our previous Benders search, and its AC \NOne\ scores match OpenLoadFlow to
$2\times10^{-4}$, 2.5 to 6 times faster than a Newton solver with reactive limits on grids up to 2\,848
buses.
\end{abstract}


\section{Introduction}\label{sec:intro}

Changing the topology of a transmission grid, by opening lines or splitting substations, can
remove \NOne\ overloads without redispatch~\cite{bacherNetworkTopologyOptimization1986,fisherOptimalTransmissionSwitching2008,hedmanOptimalTransmissionSwitching2009}.
The difficulty is combinatorial. A substation of degree $d$ admits about $2^{d-1}$ splits, so the
1\,354-bus PEGASE grid alone offers 265\,382 of them, and the \NOne\ criterion multiplies every candidate
topology by the number of contingencies. Exact formulations do not scale: on IEEE~118, the
\NOne\ switching MIP finds no feasible point in three
hours~\cite{jeanson2025scalableiterativealgorithmsolving}. Heuristics that do scale trade guarantees for
speed; a recent review names the integration of decomposition with bound-preserving search, and
the final certification of AC feasibility, as open problems~\cite{liu2026review}.

This paper starts from a physical observation. A topology action acts locally, but actions taken
close to one another interfere. The question is \emph{how much} they interfere, and whether this
can be known without computing every combination. We answer it in action coordinates. Every
opening, outage or split is a rank-one change of the network, and the exact flows after a set of
them follow from a small matrix of line outage distribution factors (LODF) between the acting
branches~\cite{guler2007generalized,ronellenfitsch2017dual}. Partition the grid into
\emph{areas}. We prove that the effects of actions in different areas superpose, up to an
interaction whose size is bounded componentwise as soon as a cross-area coupling matrix has spectral
radius below one (Theorem~\ref{thm:sup}). The hypothesis is cheap to check, and it held on every random combination of up to 32
areas of PEGASE and on all but three of the 4\,212 outages of three topologies returned by the search,
where the bound alone settled 97.5 to 99\% of the (outage, branch) pairs.

The theorem turns a decomposition of the grid into a search architecture. Tearing a network into
pieces to solve it faster is an old idea~\cite{kron1963diakoptics,happ1971piecewise}; we tear it to
explore \emph{many} networks: a topology search evaluates thousands of variants that differ only
locally, and solving the whole grid for each of them repeats almost all of the work. Each area
explores its own actions on a small view, the rest of the grid being represented exactly by a Ward
equivalent in DC~\cite{ward1949equivalent,dorfler2013kron}, or by a frozen AC equivalent; a
coordinator combines whole area variants; an exact AC \NOne\ analysis of the whole grid accepts the
final states. Theorem~\ref{thm:sup} enters the search twice. The coordinator combines the improving
variants of several areas at once, predicting their joint effect by adding their effects on every
(contingency, branch) pair; and the bound, applied to one candidate and one contingency, tells which
of the millions of pairs an area screens need no solve, because their result is the sum of the
candidate's effect and the contingency's.

\emph{Contributions.}
\begin{enumerate}
\item \emph{Area superposition with a bounded interaction} (Theorem~\ref{thm:sup}): exact
decomposition of the joint effect of rank-one actions into per-area effects plus an interaction, a
computable sufficient condition, and a componentwise bound. The exact formula is known for any set
of outages~\cite{kaiser2020collective}, and an upper bound for pairs of outages~\cite{thacker2026bounding};
the block form for sets of topology actions grouped by area, its sufficient condition and its use in
search are new.
\item \emph{A decomposed search that uses it}: areas on exact DC or frozen-AC views, whose AC accuracy
rests on a second-order locality property of the frozen outside (Proposition~\ref{prop:local}); a
coordinator that combines several areas' variants by addition; a screening that solves only the
(candidate, contingency) pairs the bound cannot decide; oracle acceptance.
\item \emph{Evidence at scale.} On PEGASE in AC with bus splits, the same overload as without the
theorem, 2.6 to 4.7 times faster, 89\% of the screened pairs settled by addition; on IEEE~118, more
decompositions made secure with half the work. The best known DC \NOne\ topology of IEEE~118 found
1\,100 times faster than our previous method; AC \NOne\ scores with bus splits computed 2.5 to 6 times
faster than LightSim2Grid~\cite{lightsim2grid} with reactive limits on five grids up to 2\,848 buses,
matching OpenLoadFlow~\cite{powsybl}.
\end{enumerate}

The frozen-Jacobian core of the AC engine is published~\cite{hunkemoller2026frozen}, and a
certificate for AC contingency screening at fixed topology has just appeared~\cite{thacker2026certified};
we use the former and discuss the latter in Section~\ref{sec:discussion}. Section~\ref{sec:problem}
states the problem, Section~\ref{sec:theory} the theory, Section~\ref{sec:search} the search and
Section~\ref{sec:results} the results.

\subsection*{Related work}

\emph{Exact and decomposed switching.} MIP formulations of (\NOne) switching~\cite{fisherOptimalTransmissionSwitching2008,hedmanOptimalTransmissionSwitching2009}
are exact but stop at a few hundred buses with \NOne; decomposition heuristics scale without a
guarantee~\cite{liu2026review}, our own Benders local search included~\cite{jeanson2026benders}.
\emph{Superposition of topology changes.} Generalised LODF give the exact effect of several
outages~\cite{guler2007generalized,ronellenfitsch2017dual}; the superposition theorem extends it to
topology changes~\cite{marot2025superposition}; Kaiser~\emph{et al.}\ quantify when two outages interact,
with a lower bound~\cite{kaiser2020collective}, and Thacker bounds the interaction of two outages from
above~\cite{thacker2026bounding}. None treats sets of topology actions, nor groups them by area.
\emph{Locality.} Failures stay inside the cells of a tree partition~\cite{guo2018tree}, and network
isolators block their spread~\cite{kaiser2021isolators}: structural zeros, which Theorem~\ref{thm:sup}
recovers as $C_x=0$, while it also covers the coupled case. \emph{AC.} The frozen-Jacobian contingency
engine~\cite{hunkemoller2026frozen} and the certified screening of~\cite{thacker2026certified} work at
fixed topology on the whole grid; MAP-Elites has been applied to topology optimization on real
grids~\cite{westerbeck2026mapelites}, without decomposition.

\section{Problem}\label{sec:problem}

Let $G=(N,E)$ be the grid. A \emph{topology} $x=(O,S)$ is a set $O\subseteq E$ of opened branches and a
set $S$ of bus splits; a split of bus $b$ assigns each branch end and injection at $b$ to one of two
nodes, as a substation coupler does~\cite{goldis2017shift,heidarifar2021ijepes}. The contingency
set $\cont$ holds the base case and every single-branch outage. The post-contingency loading of branch $r$
under contingency $c$ is $\ell_{c,r}(x)=|f_{c,r}(x)|/(\tlf\cdot\bar f_r)$, with $\bar f_r$ the
rating and $\tlf$ a uniform \emph{thermal limit factor}: a smaller $\tlf$ is a harder instance.

An outage may disconnect a part of the grid. Following the OTSD
policy~\cite{jeanson2025riskbasedapproachoptimaltransmission}, that part is de-energized rather than
counted as a violation; its load $D_c(x)$ is \emph{at risk}. Two figures of merit follow:
\begin{align}
\Risk(x) &= \textstyle\sum_{c\in\cont} D_c(x), \label{eq:risk}\\
\Phis(x) &= \textstyle\sum_{c\in\cont}\sum_{r\in E} \big(\ell_{c,r}(x)-1\big)^+ . \label{eq:phi}
\end{align}
$\Risk$ is the load exposed over all contingencies (p.u., 100~MVA base), $\Phis$ the total overload.
A topology is \emph{secure} when $\Phis(x)=0$. In AC, $\ell_{c,r}$ uses apparent power, and an outage
whose load flow diverges is counted apart. OTSD is
\begin{equation}
\min_x\ \Risk(x)\quad \text{s.t.}\quad \Phis(x)=0. \label{eq:otsd}
\end{equation}
When no secure topology exists, the problem is the front of $(\Risk,\Phis)$, and what topology
cannot remove is left to redispatch. Injections are fixed: the published dispatch balanced
proportionally, or the dispatch and voltage plan of an AC-OPF on the intact grid. A topology is
reported secure only after an exact \NOne\ analysis of the whole grid: a DC kernel, or the AC
security analysis of OpenLoadFlow~\cite{powsybl}. Every run starts cold: nothing is carried over
from earlier runs.

\emph{Why a thermal limit factor.} With their published dispatch, test cases are either barely
stressed in \NOne\ or infeasible at nominal ratings. \NOne\ switching studies therefore relax
ratings, to 125\%~\cite{hedmanOptimalTransmissionSwitching2009,heidarifar2021ijepes} or uniformly, as our
earlier studies did with $\tlf=1.5$ on IEEE~118~\cite{jeanson2025scalableiterativealgorithmsolving,jeanson2026benders}.
A uniform factor has a drawback: as $\tlf$ grows, the remaining overload concentrates on a few
pairs that no topology can cure, and the instance looks hard while it is merely infeasible. These are
the pairs $(c,b)$ where $\{c,b\}$ is a two-edge cut: after the outage of $c$, branch $b$ is the only
link between the two sides, and it carries their net exchange whatever the openings and splits, which
add no path. Only de-energizing part of a side, at a cost in $\Risk$, changes that flow (in AC, losses
and voltages move it slightly). We report the overload of every instance split into this \emph{floor}
and the \emph{curable} rest.

\section{Theory}\label{sec:theory}

\subsection{Areas, terminals and exact composition}

Partition the branches into \emph{areas} $k\in\areas$ and a coordinator. A bus all of whose branches
belong to area $k$ is \emph{interior} to $k$ ($I_k$); every other bus is a \emph{terminal}
($K$), and $K_k$ denotes the terminals of area $k$. No branch joins the interiors of two areas, so
the equations of $I_k$ involve only $x_{I_k}$ and $x_{K_k}$. In DC with distributed slack, the
unknowns are the angles (reference removed) and the slack $d$; we count $d$ among the terminals of
every area.

\begin{lemma}[Exact composition]\label{lem:comp}
Let each area $k$ take an action $a_k$ that keeps its interior matrix $B^k_{II}(a_k)$ nonsingular. Then
the terminal state solves
\begin{equation}\label{eq:coordinator}
\Bigl(R_0+\textstyle\sum_k E_k(a_k)\Bigr)x_K = p_K+\textstyle\sum_k l_k(a_k),
\end{equation}
with $E_k=B^k_{KI}(B^k_{II})^{-1}B^k_{IK}$ subtracted from $B^k_{KK}$ (the Ward equivalent of area $k$ on
$K_k$) and $l_k$ its injections carried to the terminals; the interior of area $k$ is then an affine
function of $x_{K_k}$ alone.
\end{lemma}
This is block elimination~\cite{ward1949equivalent,kron1963diakoptics,happ1971piecewise,dorfler2013kron};
we use it as the frame, not as a contribution. In AC, the same elimination holds locally around a
point where the interior Jacobians are nonsingular (implicit function theorem); linearised at the
intact operating point, $E_k$ becomes the Schur complement of the frozen Jacobian, a \emph{frozen AC Ward}
equivalent.

\subsection{Actions are rank one}

An opening or an outage of branch $e$ changes the susceptance matrix by $-b_e u_eu_e^\top$, with
$u_e$ the incidence vector of $e$. A split is of the same kind. In a node-breaker model the two
sections of a bus are joined by a coupler, and splitting opens it; in a bus-branch model we move
the branches of one side to a new node joined to the old one by a coupler of reactance $\xi$, and the
split is the opening of that coupler, exact as $\xi\to0$. Every action of this paper is therefore
the removal of one branch. Let $f^0$ be the base flows, $\Psi_{\ell e}$ the flow on $\ell$ per unit of
transfer across the ends of $e$, and $L_{\ell e}=\Psi_{\ell e}/(1-\Psi_{ee})$ the LODF.

\begin{lemma}[Generalised LODF~\cite{guler2007generalized,ronellenfitsch2017dual}]\label{lem:glodf}
For a set $S$ of removed branches, none a bridge, let $C_S=(L_{ab})_{a,b\in S}$ with zero diagonal. $I-C_S$ is
nonsingular if and only if the removal of $S$ leaves the grid connected, and then
\begin{equation}\label{eq:glodf}
f_\ell(S)=f^0_\ell+L_{\ell S}\,t,\qquad (I-C_S)\,t=f^0_S .
\end{equation}
\end{lemma}
$t_a$ is the flow that branch $a$ would carry and that the removal redistributes. A contingency is
one more removed branch, so the \NOne\ of a topology with $m$ actions is a family of systems of
size $m+1$.

\subsection{Area superposition and its certificate}

Group the elements of $S$ by area, $S=\bigcup_kS_k$; an outage belongs to the area of its branch, a
split to the area of the branches it moves. Split $C_S=C_d+C_x$ into its diagonal blocks (pairs in the
same area) and its cross-area part. Define
\begin{equation}\label{eq:K}
t^d=(I-C_d)^{-1}f^0_S,\qquad K=(I-C_d)^{-1}C_x .
\end{equation}
$t^d$ is what each area computes alone, with the other areas at their base topology:
$f(S_k)=f^0+L_{\cdot S_k}t^d_{S_k}$. The \emph{superposed} flows are
$f^{\sup}=f^0+\sum_k\bigl(f(S_k)-f^0\bigr)=f^0+L_{\cdot S}\,t^d$.

\begin{theorem}[Area superposition]\label{thm:sup}
Assume each area's own removal $S_k$ leaves the grid connected and $\rho(|K|)<1$, where $|K|$ is
the entrywise modulus and $\rho$ the spectral radius. Then the joint removal $S$ leaves the grid
connected, and for every branch $\ell$
\begin{align}
f_\ell(S)&=f^{\sup}_\ell+L_{\ell S}\,(t-t^d), \label{eq:exp}\\
t-t^d&=\textstyle\sum_{n\ge1}K^nt^d, \nonumber\\
\bigl|f_\ell(S)-f^{\sup}_\ell\bigr|&\le\beta_\ell:=|L_{\ell S}|\,(I-|K|)^{-1}|K|\,|t^d| . \label{eq:beta}
\end{align}
\end{theorem}
\begin{proof}
$(I-C_d)(I-K)=I-C_d-C_x=I-C_S$. $I-C_d$ is block diagonal with blocks $I-C_{S_kS_k}$, nonsingular by
Lemma~\ref{lem:glodf} applied to each area. Since $\rho(K)\le\rho(|K|)<1$, $I-K$ is nonsingular, hence
so is $I-C_S$, and Lemma~\ref{lem:glodf} gives connectedness and~\eqref{eq:glodf}. Then
$t=(I-C_S)^{-1}f^0_S=(I-K)^{-1}t^d$, so $t-t^d=(I-K)^{-1}Kt^d=\sum_{n\ge1}K^nt^d$, and
$f_\ell(S)-f^{\sup}_\ell=L_{\ell S}(t-t^d)$. Entrywise, $|K^n|\le|K|^n$, and the Neumann series of
$|K|$ converges to $(I-|K|)^{-1}$ because $\rho(|K|)<1$; hence $|t-t^d|\le(I-|K|)^{-1}|K||t^d|$,
and~\eqref{eq:beta} follows.
\end{proof}

\begin{corollary}[What the theorem buys]\label{cor:use}
\begin{enumerate}
\item \emph{Exact zeros.} If $C_x=0$, the areas' effects superpose exactly: $f(S)=f^{\sup}$.
\item \emph{Decisions from the areas' results.} For an outage $c$ and a branch $\ell$, if
$|f^{\sup}_\ell|+\beta_\ell\le\tlf\,\bar f_\ell$ the pair is secure; if
$|f^{\sup}_\ell|-\beta_\ell>\tlf\,\bar f_\ell$ it is violated. Only the remaining pairs need the exact
solve~\eqref{eq:glodf}.
\item \emph{Certified composition.} If every pair passes the first test for every contingency, the
combined topology is \NOne\ secure, although no flow of the combination was computed.
\item \emph{Combining by addition.} Since flows add up to within $\beta$, the effect of any combination
of area variants is predicted from the areas' own results. The coordinator can therefore look for
\emph{complementary} variants, each relieving a branch that another loads, which a search changing one
thing at a time never accepts, without solving a single combination.
\item \emph{One candidate, one contingency.} For $S=\{a,c\}$, an action $a$ and an outage $c$ in
different areas, $t^d=f^0_S$ and the interaction is $L_{\ell a}(t_a-f^0_a)+L_{\ell c}(t_c-f^0_c)$.
Since $|L_{\ell e}|\le1$ (a unit transfer across the ends of $e$ in the grid without $e$ puts at most
one unit on any branch),
\begin{equation}\label{eq:pair}
\bigl|f_\ell(S)-f^{\sup}_\ell\bigr|\le\varepsilon_{ac}:=|t_a-f^0_a|+|t_c-f^0_c|
\end{equation}
for every branch $\ell$; this is the pair setting of~\cite{thacker2026bounding}, with a componentwise bound. To first order in $\rho(|K|)=\sqrt{|L_{ac}L_{ca}|}$, $t_a-f^0_a$ is the
change of the flow on $a$ caused by the outage of $c$, and $t_c-f^0_c$ the change of the flow on $c$
caused by $a$. Both are read from computations a search does anyway: the contingency alone and the
candidate alone. Wherever $\varepsilon_{ac}$ cannot move a branch across its limit, the candidate's
result under $c$ is the sum of the two, and needs no solve.
\end{enumerate}
\end{corollary}

The proof uses only the structure $(I-C_S)\,t=f^0_S$, which holds for rank-one changes of any
nonsingular linear system (Sherman--Morrison--Woodbury). It applies verbatim to the frozen AC
operator of Section~\ref{sec:frozen}, that is, to the first pass of the AC engine; the later passes,
which carry the nonlinearity, are not covered.

\emph{Why action coordinates.} A first attempt bounded the same interaction with operator norms of
the Ward matrices in~\eqref{eq:coordinator}. The contraction factor that such a bound requires was never
below one: 440 on IEEE~118, $2.7\times10^5$ on PEGASE. A single opening is not a small perturbation of
the terminal system, but it is a rank-one one, and in LODF coordinates the cross-area couplings are
dimensionless transfer ratios, mostly small. Section~\ref{sec:resthm} shows $\rho(|K|)<1$ in all
cases measured except three near-islandings. For two actions, $\rho(|K|)$ reduces to $\sqrt{|L_{ab}L_{ba}|}$ up to the areas' own
responses, the quantity Kaiser~\emph{et al.}\ identified as the predictor of collective
effects~\cite{kaiser2020collective}, but used there as a lower bound, and the coupling that bounds the
interaction of two outages from above~\cite{thacker2026bounding}; Theorem~\ref{thm:sup} extends that
certificate to sets of actions grouped by area.

\subsection{The frozen outside in AC}\label{sec:frozen}

In AC, let $F(x)=0$ be the power-flow equations with distributed slack, $x_0$ the intact solution,
$J_0$ its Jacobian. The engine~\cite{hunkemoller2026frozen} keeps $J_0$ and represents an action or an
outage as a low-rank change $D$ of the slopes; it solves $J_\star\Delta=-r$, $J_\star=J_0+D$, by
Woodbury updates, and repeats on the new mismatch $r$ (chord iterations, or \emph{passes}). Reactive
limits are handled by switching units between PV and PQ between passes. An area evaluates on a
\emph{view} $Z$, a set of buses that contains its own. Mismatches are evaluated on $Z$ only; the outside
$O$ is never evaluated.

\begin{proposition}[Second-order locality of the frozen outside]\label{prop:local}
Assume $D$ is supported on the rows of $Z$, every pass solves $J_\star\Delta=-r$ with $r$ supported
on $Z$, and $J$ is Lipschitz on the rows of $O$ with constant $L_O$. Then after any number of passes,
at the point $\hat x$ they reach,
\begin{equation}\label{eq:local}
\|F_O(\hat x)\|\le\tfrac12\,L_O\,\|\hat x-x_0\|_{\bar O}^2 ,
\end{equation}
where $\bar O$ holds the coordinates that the rows of $O$ depend on.
\end{proposition}
\begin{proof}
$F_O(x_0)=0$, since neither the action nor a regime change touches the rows of $O$. On those rows
$J_\star=J_0$, and each pass has $r_O=0$, so $J_{0,O\cdot}\Delta=0$ for every pass and for their sum
$\hat x-x_0$. Taylor's theorem along $[x_0,\hat x]$ leaves the remainder alone.
\end{proof}
The outside therefore errs only at second order in its own drift, which is small because the
action is local. On IEEE~118 at $\tlf=1.4$, over 100 outages, the outside residual was 0.7\% of the
inside one (median). The proposition explains why the views are accurate; it does not certify
an AC state. We return to certification in Section~\ref{sec:discussion}.

\section{Decomposed Search}\label{sec:search}

\begin{figure}[t]\centering
\begin{tikzpicture}[font=\footnotesize, node distance=4mm,
  area/.style={draw=sblue, fill=sblue!8, rounded corners=2pt, minimum width=17mm, minimum height=9mm, align=center},
  coordinator/.style={draw=sorange, fill=sorange!10, rounded corners=2pt, minimum width=56mm, minimum height=8mm, align=center},
  orc/.style={draw=saqua, fill=saqua!10, rounded corners=2pt, minimum width=56mm, minimum height=7mm, align=center},
  arr/.style={-{Stealth[length=2mm]}, thick, muted}]
\node[area] (l1) {area 1\\ \tiny view; pairs screened};
\node[area, right=of l1] (l2) {area 2\\ \tiny view; pairs screened};
\node[area, right=of l2] (l3) {area $n$\\ \tiny view; pairs screened};
\node[coordinator, above=9mm of l2] (r) {coordinator: combine whole variants\\ \tiny exact terminal system (Lemma~\ref{lem:comp}); combination by addition (Thm.~\ref{thm:sup})};
\node[orc, above=6mm of r] (o) {oracle: exact \NOne\ of the whole grid (DC kernel / OpenLoadFlow)};
\foreach \l in {l1,l2,l3}{\draw[arr] (\l.north) -- node[left, pos=.45]{\tiny variants} (r.south -| \l.north);}
\draw[arr] (r) -- node[right]{\tiny final states only} (o);
\end{tikzpicture}
\caption{Decomposed search. Areas explore their own actions on small views (exact Ward outside in DC,
frozen AC Ward in AC), solving only the (candidate, contingency) pairs that the bound of Theorem~\ref{thm:sup} cannot settle, and export variants with their effects; the coordinator combines whole variants of several areas by addition;
the oracle accepts.}
\label{fig:arch}
\end{figure}
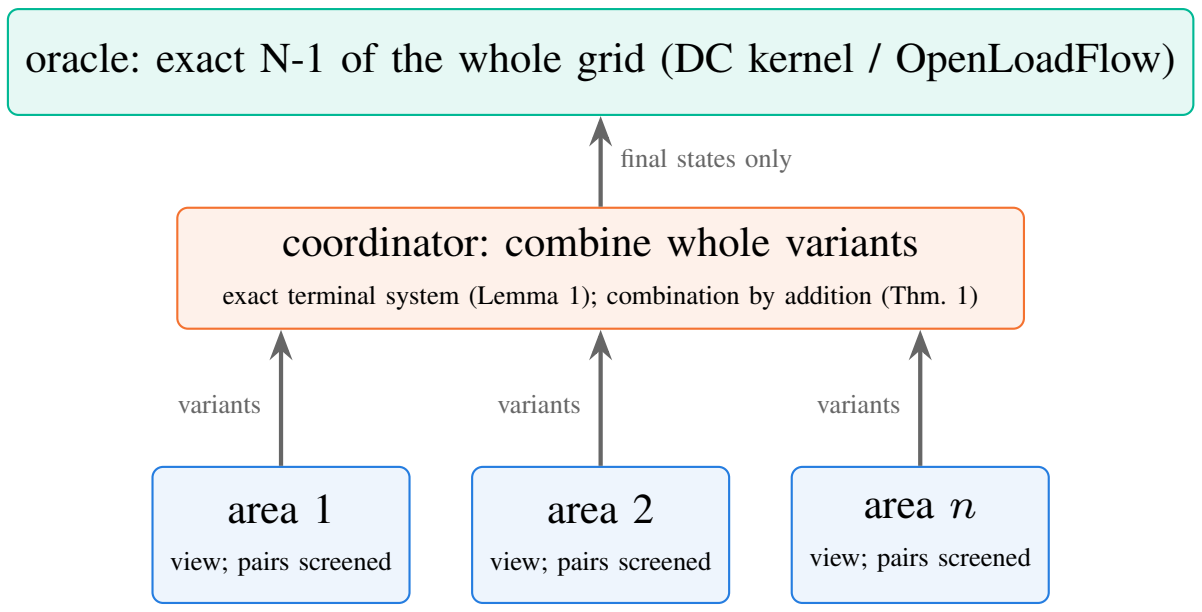

The search works at two levels, areas and coordinator, and an oracle accepts its results (Fig.~\ref{fig:arch}).

\emph{Areas.} An area owns its branches and substations. Given the current state and its
worst contingencies, it proposes \emph{variants}: sets of its own openings and splits, each with its
effect on the flows. It evaluates them on its view, where the rest of the grid is the Ward equivalent
of Lemma~\ref{lem:comp} (DC, exact) or the frozen AC equivalent (AC, Proposition~\ref{prop:local}).
Bus splits are numerous, $2^{d-1}$ per substation of degree $d$; near-identical masks are grouped and
only one representative per group is screened, the best groups being then read in full.

\emph{Coordinator.} The coordinator never alters an area's variant. It combines whole variants, one
per area, and scores each combination exactly through the terminal system~\eqref{eq:coordinator}, whose
size is that of the terminal set. Theorem~\ref{thm:sup} is what makes this division of labour sound: a
combination is, up to a bounded margin, the sum of what the areas computed alone, so that an area can
rank its variants without knowing the others' choices. Four coordinators are used. The \emph{greedy}
one keeps at each step the best single variant. The \emph{superposition} coordinator starts from the
same candidates, each with its own full \NOne: it adds the improving variants of different areas one
by one, in order of improvement, as long as the sum of their changes of loading on every
(contingency, branch) pair predicts a lower overload, up to a set number of areas; one \NOne\ of the
combination checks the prediction, and half the set is tried if it fails. Adding flows, not
overloads, is what Theorem~\ref{thm:sup} allows: two variants that relieve the same branch are not
counted twice. The coordinator does not evaluate $\rho(|K|)$ for the combination: checking it by
one \NOne\ costs little next to a step's screening. The general bound~\eqref{eq:beta} is what explains
why the prediction holds, the couplings between the areas that act together being small
(Section~\ref{sec:resthm}), not a test the search runs. The \emph{joint} one, used in DC, runs repair rounds in which the areas answer with variants and the
coordinator swaps whole variants. A quality-diversity archive (MAP-Elites~\cite{mouret2015illuminating}) recombines
variants and keeps a population of secure topologies.

\emph{Screening by the bound.} At each step every area screens each of its candidates under the worst
contingencies, millions of (candidate, contingency) pairs on PEGASE. With the bound~\eqref{eq:pair},
an area first solves each candidate once without contingency; for a pair $(a,c)$ it then adds the
candidate's changes of loading to the contingency's, computes $\varepsilon_{ac}$ from the two flow
changes, and solves the pair only if $\varepsilon_{ac}$, divided by the ratings of the branches near
their limit, could change the overload by more than a set tolerance. In AC the bound is a first-order
statement, applied to the views' flows; the candidates the screening ranks first still get a full
\NOne, and the oracle still judges the final state.

\emph{Oracle.} Only final states go to the exact \NOne\ analysis of the whole grid. In DC it is a
kernel that recomputes every contingency; in AC it is OpenLoadFlow's security analysis with reactive
limits. A state is reported secure only if the oracle agrees.

\emph{Engines.} Every engine answers the same requests: a state, a set of contingencies, the
monitored branches. The DC engine is Ward: composition by areas (Lemma~\ref{lem:comp}); two
whole-grid engines served only to check that its scores are exact. The AC engine
is the frozen grid of Section~\ref{sec:frozen}: the AC Jacobian of the intact grid is factorized once,
by composition from the areas; every outage, opening or split is a few injections on it, corrected by
passes until the mismatch on the view is below tolerance; the contraction rate of the passes flags
diverging outages~\cite{hunkemoller2026frozen}.

\section{Results}\label{sec:results}

\emph{Setup.} Grids from PGLib~\cite{babaeinejadsarookolaeePowerGridLibrary2021}: IEEE~118,
PEGASE~1354, RTE~1888 and RTE~2848, imported into PowSyBl with their AC-OPF dispatch and voltage plan
for the AC runs and the large DC runs; IEEE~118 with its published dispatch for the DC comparison with
earlier work. Areas are clusters of branches built from the graph alone, before any search. The generator first
cuts off every piece hanging from a single articulation bus of the grid (such a piece has one
terminal); it then splits the rest by seeded region growing followed by an iterated local search that
minimizes the largest and the total number of terminal buses of the areas, within a size window of
$\pm30\%$ around the mean. In AC the boundary never passes through a transformer only, and on PEGASE
areas are capped at 40 branches, which gives 107 areas. On IEEE~118 we use 34 decompositions (9 to 15
areas, two objectives, several seeds); on PEGASE one. No electrical quantity enters the clustering.
Times are on an Apple~M3 laptop, in Julia, from a cold start, compilation excluded; single-threaded
unless stated, the comparisons of Section~\ref{sec:resuse} on eight threads on both sides. Every figure is rendered from the run's dump, which records the configuration.

\subsection{The certificate holds}\label{sec:resthm}

\begin{figure}[t]\centering
\includegraphics[width=\columnwidth]{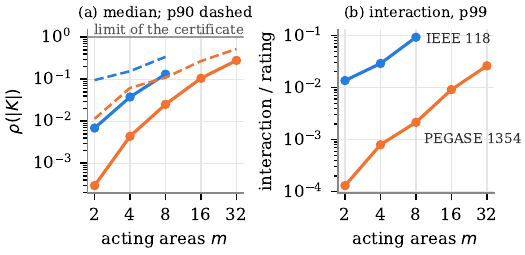}
\caption{Theorem~\ref{thm:sup} on random combinations: $m$ areas each open one branch, plus one outage;
100 samples per point. (a) The certificate $\rho(|K|)$, always below one. (b) The interaction between
areas, as a share of the rating, 99th percentile over all branches.}
\label{fig:thm}
\end{figure}

\emph{Random combinations.} In each sample, $m$ areas open one random non-bridge branch each and one
random outage is added; 100 samples per $m$, DC. The formula~\eqref{eq:glodf} matches a direct solve
to $10^{-11}$. Fig.~\ref{fig:thm} gives the certificate and the interaction.
\begin{itemize}
\item $\rho(|K|)<1$ in \emph{every} sample, on both grids. On PEGASE its median is $3\times10^{-4}$ for
two acting areas, 0.025 for eight and 0.28 for 32 (90th percentile 0.53).
\item The bound~\eqref{eq:beta} was never violated. Where the interaction exceeds $10^{-6}$ of the rating, the bound
is 1.1 to 4 times the true value (median), 3 to 20 times at the 90th percentile.
\item The interaction is small and often exactly zero: 44 to 60\% of the branches of PEGASE see none,
and its 99th percentile is $10^{-4}$ of the rating for two acting areas, $2\times10^{-3}$ for eight,
0.026 for 32. Its maximum, 0.84 of a rating at $m=32$, shows why a certificate is needed rather than an
assumption of independence.
\end{itemize}

\emph{A state chosen by the search.} Random actions are a weak test: a search picks actions that
cooperate. We therefore took the final DC state of the PEGASE search of Section~\ref{sec:resfloor}
(seven openings and seven splits in eight areas, splits as rank-one couplers) and evaluated its
whole \NOne, 1\,407 non-islanding outages. The certificate held for every outage (median 0.50, maximum
0.88), and the bound was never violated. The interaction is real here: 19\% of a rating at the 99th
percentile, 126\% at the maximum. Yet the superposition and the bound alone decide 97.5\% of the
2.79 million (outage, branch) pairs; 2.5\% need the exact solve. On a second state, the DC result at
$\tlf=1.4$ (nine openings and two splits in five areas), the certificate held for 1\,412 of 1\,413
outages and the bound settled 99.0\% of the pairs. The one outage where $\rho(|K|)=1.01$ is also the only
one where the system~\eqref{eq:glodf} is nearly singular: the combination almost islands the grid, and
the certificate fails exactly where it should. A third state, the DC result at $\tlf=1.2$ (16 openings
and ten splits in 13 areas), gives the same picture: certificate held for 1\,390 of 1\,392 outages, the
two exceptions ($\rho=1.01$) being again the two nearly singular systems; bound never violated;
98.8\% of 2.74 million pairs settled.

\subsection{IEEE 118 in DC: the best known topology, three orders of magnitude faster}

On the instance of our earlier studies (IEEE~118, merged circuits, $\tlf=1.5$, openings, OTSD), the
intact grid is insecure ($\Phis=0.94$). The decomposed search reaches risk 4.75, the best value known
for this instance, after 3.7 to 3.9~s with the Ward engine (three runs),
from a cold start, and returns 18 secure topologies (Table~\ref{tab:dcrace}). Its scores are
identical to those of a whole-grid solve, as Lemma~\ref{lem:comp} requires.

\begin{table}[t]\centering\footnotesize
\caption{IEEE~118, $\tlf=1.5$, DC OTSD: time to the best known risk}\label{tab:dcrace}
\begin{tabular}{@{}lrrr@{}}
\toprule
method & risk & time (s) & secure topologies \\
\midrule
\NOne\ MIP (Gurobi)~\cite{jeanson2025scalableiterativealgorithmsolving} & -- & $>10\,800$ & 0 \\
iterative heuristic~\cite{jeanson2025scalableiterativealgorithmsolving} & 7.90 & 80 & 1 \\
Benders local search, $H{=}3$~\cite{jeanson2026benders} & 5.29 & 81 & 1 \\
Benders local search, $H{=}6$~\cite{jeanson2026benders} & 4.75 & $\approx4\,350$ & 1 \\
\textbf{decomposed search} (Ward) & \textbf{4.75} & \textbf{3.7--3.9} & \textbf{18} \\
\bottomrule
\end{tabular}
\end{table}

\subsection{PEGASE: what topology can cure, cured}\label{sec:resfloor}

\begin{figure}[t]\centering
\includegraphics[width=\columnwidth]{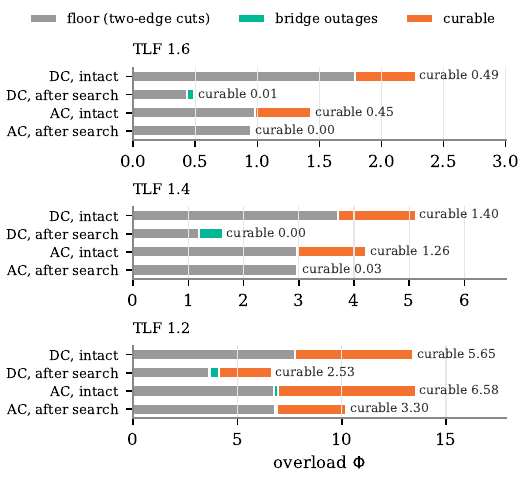}
\caption{PEGASE~1354, AC-OPF dispatch: overload split into the floor
(two-edge cuts), bridge outages and the curable part, before and after the search. AC: greedy
coordinator at $\tlf=1.6$, search with Theorem~\ref{thm:sup} below; no de-energization; verified by
OpenLoadFlow. DC: joint coordinator, de-energization allowed.}
\label{fig:floor}
\end{figure}

\emph{Instances.} PEGASE~1354 with its AC-OPF dispatch is \NOne\ insecure at every $\tlf$ we tried.
Fig.~\ref{fig:floor} (intact rows) splits each instance's overload into floor and curable part (Section~\ref{sec:problem}). As
$\tlf$ grows, the floor takes most of it: in AC, 69\% at $\tlf=1.6$, 70\% at 1.4, 50\% at 1.2. At
$\tlf=1.0$ (published ratings) the DC overload is $\Phis=57.8$, of which 35.7 is curable, spread over
1\,653 (outage, branch) pairs. Two outages diverge in AC at every $\tlf$; both lie inside two-edge cuts.

\emph{Searches.} The AC runs use the screening of Section~\ref{sec:search}, without de-energization: each step,
every area screens its openings and splits (47\,116 split groups) on its two-hop view under the worst
contingencies (8 at $\tlf=1.6$, 32 below), the best candidates (8, resp.\ 24) get a full \NOne\ by
passes, and the best one is kept; below $\tlf=1.6$, when no single change improves, pairs among the six
best candidates of each area are tried. A step screens one to four million (candidate, contingency)
pairs. At $\tlf=1.6$ the greedy coordinator runs on one thread; at 1.4 and 1.2 the search uses
Theorem~\ref{thm:sup} (superposition coordinator and screening by the bound, Section~\ref{sec:resuse}) on
eight threads. OpenLoadFlow judges the final state. The DC runs use
the joint coordinator, repair rounds in which the areas answer with variants and the coordinator swaps whole
variants, with the Ward engine, and may de-energize.
\begin{itemize}
\item \emph{$\tlf=1.6$.} AC: the curable 0.45 is removed entirely, with three splits ($\Phis$ 1.43 to
0.948, OpenLoadFlow 0.952, 232~s). DC: of the curable 0.49, 0.006 is left, with seven openings and seven
splits in 150~s; the search also de-energized some floor pairs, at a risk of 318 against 233.
\item \emph{$\tlf=1.4$.} AC: curable 1.26 to 0.029 (98\%), three openings and eight splits, $\Phis$ 4.22 to
3.00 (OpenLoadFlow), 251~s. With the settings used at 1.6 (eight contingencies screened per
step, no pairs) the search stalled at a curable 0.30: breadth, not the engine, was the limit. DC,
40~min: curable 1.40 to 0, with 20 openings and seven splits; $\Phis$ 5.12 to 1.62, of which 1.18 on
the floor and 0.44 on outages of branches that the openings turned into bridges (risk 233 to 321).
\item \emph{$\tlf=1.2$.} AC: curable 6.58 to 3.30 ($-50\%$), two openings and 13 splits,
$\Phis$ 13.55 to 10.19 (OpenLoadFlow), 326~s, after which no single change and no pair inside an area
improves. DC, 30~min, de-energization allowed: curable
5.65 to 2.53 ($-55\%$), and the floor itself from 7.76 to 3.66 by de-energizing sides of two-edge cuts
(risk 233 to 322), with 16 openings and ten splits; $\Phis$ 13.4 to 6.63, of which 0.44 on outages of
branches that the openings turned into bridges.
\end{itemize}
\begin{figure}[t]\centering
\includegraphics[width=\columnwidth]{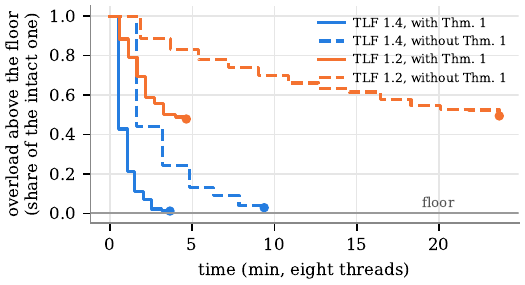}
\caption{AC searches on PEGASE: overload above the floor, as a share of the intact one, after each step
(engine values; start, floor and final state from the exact AC oracle), eight threads, with and
without Theorem~\ref{thm:sup} in the search. At $\tlf=1.4$ both nearly reach the floor; at 1.2 both stop
halfway.}
\label{fig:traj}
\end{figure}

Fig.~\ref{fig:traj} shows the descent, with and without the theorem. What remains at $\tlf=1.6$ and 1.4 lies almost entirely on the floor: the instances are solved up to what topology can
do, and what is left is a choice between exposing load and redispatch. The floor is a lower bound,
not the optimum, so at $\tlf=1.2$ we cannot say how much of the remaining curable overload topology
could still remove.

\emph{How deep a view.} In the simulations an area's view is its buses plus a crown of $h$ hops, with
$h=2$ throughout. A deeper crown makes the frozen outside more accurate (Proposition~\ref{prop:local}
bounds its error by the drift at the boundary) but costs more; at three hops the view of a PEGASE area
is already as expensive as the whole grid. We set $h$ on the random states of Table~\ref{tab:speed},
comparing the same engine on views and on the whole grid (errors below are against the whole-grid
engine; Table~\ref{tab:speed} measures against LightSim2Grid). At one hop, \NOne\ scores are 3 to 4.4
times faster on the three large grids, but the overload is off by 84\% on RTE~2848 (a branch that a
contingency loads from 0.46 to 1.08 lies outside the crown) and seven diverging outages are
misjudged. At two hops the gain is 1.9 to 2.5 on these grids, the median error on the overload
$10^{-4}$ on PEGASE, $3\times10^{-3}$ on RTE~1888 and 6\% on RTE~2848, and at most three diverging
outages are misjudged. At three hops the error falls further, but the gain is gone (0.9 to 1.3). Two
hops is the smallest crown that keeps the error below 1\% on PEGASE and RTE~1888; on RTE~2848 the
remaining 6\% comes from rows outside the view read linearly, which the oracle catches. In the search the gain is larger, because a candidate's view
is solved many times: on PEGASE at $\tlf=1.6$, the first screening step takes 142~s on two-hop views
against 958~s on the whole grid, for the same choice.

\subsection{The theorem at work in the search}\label{sec:resuse}

The two uses of Theorem~\ref{thm:sup} of Section~\ref{sec:search} were added to the AC search and
compared with the same search without them (Table~\ref{tab:use}).

\emph{Combination by addition.} On IEEE~118 at $\tlf=1.5$, over the 34 decompositions, the
superposition coordinator combined two to eight areas in 72 steps; its predicted overload was within
0.006 of the checked one (median), 0.025 at worst. It halves the number of steps, \NOne\ analyses and
screened pairs, and leaves fewer runs stuck: 31 of 34 final states are confirmed secure by
OpenLoadFlow, against 24. (Both use a guard of 0.5\% on the engine's ratings, the oracle keeping the
true ones: without it, every run ended on a state the engine held secure and the oracle refused, by a
$2.5\times10^{-3}$ error on the branch the search had driven to its limit.) On PEGASE the prediction
error was $10^{-4}$ to 0.04 on overloads of 3 to 12, with up to four areas combined at once.

\emph{Screening by the bound.} On PEGASE, 89\% of the (candidate, contingency) pairs are settled
by~\eqref{eq:pair} at a tolerance of 0.01 on the overload, and the screening of a step falls from 124~s
to 28~s for the same choice. In AC the bound is first order: checked against solves of every pair, the
mean error on the overload of the settled pairs is $2\times10^{-4}$, but 10\% of all pairs exceed
their bound, nearly all where the bound is near zero and the two views the superposition combines
differ by numerical noise; among the pairs the bound sends to a solve, 0.1\% exceed it. In AC the
bound is therefore a screening rule, not a certificate.

\begin{table}[t]\centering\footnotesize
\caption{The theorem in the AC search (eight threads; overload and curable part from OpenLoadFlow)}\label{tab:use}
\begin{tabular}{@{}llrrrr@{}}
\toprule
instance & search & $\Phis$ & curable & steps & time (s)\\
\midrule
PEGASE, $\tlf=1.2$ & without & 10.21 & 3.40 & 13 & 1\,537\\
 & with & 10.19 & 3.30 & 8 & \textbf{326}\\
PEGASE, $\tlf=1.4$ & without & 2.989 & 0.045 & 6 & 665\\
 & with & 2.996 & 0.029 & 7 & \textbf{251}\\
\midrule
IEEE~118, $\tlf=1.5$, & without & \multicolumn{4}{l}{24/34 secure; 235 steps, 8\,036 \NOne}\\
34 decompositions & addition & \multicolumn{4}{l}{\textbf{31/34} secure; 118 steps, 3\,861 \NOne}\\
\bottomrule
\end{tabular}
\end{table}

At equal quality, the search with the theorem is 4.7 times faster at $\tlf=1.2$ and 2.6 times at 1.4
(Table~\ref{tab:use}): the bound divides the cost of a step by about three, and combination by
addition removes steps where several areas can improve at once (13 to 8 at $\tlf=1.2$; none at 1.4,
where the curable overload is concentrated). At $\tlf=1.2$, 3.3 of the 6.58 curable overload remain:
the instance is the open one of this paper.

\subsection{The AC engine: as exact as the oracle where it matters}

\emph{Against OpenLoadFlow.} On the whole grid, on IEEE~118 (24\,083 outages over states of earlier runs and random
openings) and PEGASE (random openings and the 373 states of a DC search), the error on post-contingency
loadings of the rows loaded above 0.8 is $2\times10^{-4}$ (median), $10^{-3}$ at the 95th percentile.
On the whole grid, every diverging outage is flagged: 85 of 85 on IEEE~118, 239 of 239 on PEGASE; of the
diverging base cases, 8 of 9 and 283 of 283. The views trade some of this for speed (Table~\ref{tab:speed}).

\emph{Ranking an area's candidates.} On IEEE~118, 2\,000 (candidate, outage) pairs under the hardest
outages: rank agreement with OpenLoadFlow 0.99, at 0.06--0.14~ms per pair.

\emph{Against a good Newton.} The fair reference is LightSim2Grid~\cite{lightsim2grid}, with reactive
limits. Table~\ref{tab:speed} gives, on random states of one to eight changes, the speed-up of the
area views (two hops) at equal tolerance, and the quality of the ranking. On PEGASE, the frozen
engine on the whole grid is already 2.5 times faster; the two-hop views add a factor 2.4. Composing the linear
grid from the areas takes 6~ms on PEGASE and 28~ms on RTE~2848, against 0.67~s and 6.3~s for the whole
inverse.

\begin{table}[t]\centering\footnotesize
\caption{AC \NOne\ with reactive limits: area views at two hops against LightSim2Grid at equal tolerance (errors, rankings and divergences against LightSim2Grid)}\label{tab:speed}
\begin{tabular}{@{}lrrrrr@{}}
\toprule
grid & states & gain & $\Phis$ err. & best 10\% & missed/false div.\\
\midrule
IEEE 118 & 360 & 4.0 & 2\% & 34/36 & 28 / 99 \\
IEEE 300 & 22 & 3.6 & 23\% & 1/3 & 38 / 54 \\
PEGASE & 188 & 6.0 & 0.1\% & 18/18 & 3 / 30 \\
RTE 1888 & 75 & 3.2 & 0.1\% & 7/7 & 0 / 3 \\
RTE 2848 & 79 & 2.5\textsuperscript{a} & 7\% & 6/7 & 2 / 1 \\
\bottomrule
\multicolumn{6}{@{}p{0.95\columnwidth}@{}}{\scriptsize \textsuperscript{a} 9.0 without watching units near their reactive limit (the default since); same ranking.}
\end{tabular}
\end{table}

On IEEE~300 three outages are flagged as diverging in nearly every state, which inflates the error on
$\Phis$; a Newton on the flagged outages only would settle them. Without reactive limits, LightSim2Grid
is as fast as the views on two grids, but misses most divergences (312 of 345 on IEEE~118).

\subsection{Bus splits at scale}

PEGASE offers 265\,382 splits. Grouping near-identical masks leaves 47\,116 candidates and loses
nothing: the greedy AC search reaches the same state with groups as with every split (Table~\ref{tab:splits}),
four times faster. Screening 240 splits on the six areas nearest the overloads takes 6.3~s on the views
against 70~s on the whole grid, with the same best candidate.

\begin{table}[t]\centering\footnotesize
\caption{PEGASE, AC, $\tlf=1.6$, greedy coordinator: candidate splits}\label{tab:splits}
\begin{tabular}{@{}lrrrr@{}}
\toprule
candidates & splits & $\Phis$ & OpenLoadFlow & time (s)\\
\midrule
120 per substation & 14\,588 & 0.961 & 0.964 & 73\\
groups & 47\,116 & 0.948 & 0.952 & 232\\
all & 265\,382 & 0.948 & 0.952 & 940\\
\bottomrule
\end{tabular}
\end{table}

\subsection{AC on IEEE 118}

At $\tlf=1.5$ with its AC-OPF dispatch, the intact grid is secure in DC but not in AC. With its default settings, the greedy coordinator reaches a secure state in
2.7~s, confirmed by OpenLoadFlow; the MAP-Elites coordinator in 53~s, where the previous AC engine found
none in 180~s.

\section{Discussion}\label{sec:discussion}

\emph{What is certified, and what is not.} In DC, Lemma~\ref{lem:comp} makes every score exact, and
Theorem~\ref{thm:sup} bounds what the areas miss when they work alone; both are checked to machine
precision against direct solves. In AC, nothing in the search is certified: the views rest on
Proposition~\ref{prop:local}, the scores are validated against OpenLoadFlow, and acceptance belongs to
the oracle. A rigorous AC certificate at fixed topology now exists~\cite{thacker2026certified}; it
starts from the base-case Jacobian our engine already holds, and its cost, which is its weak point
at scale, is paid only on the few states the oracle receives. Our own attempt at a regime-wise
certificate failed on reactive limits: units sitting on their limit belong to two regimes at once,
and a Jacobian frozen in one does not contract in the other.

\emph{Decompositions.} The theorem holds for any partition, but its constants do not: the certificate,
the share of pairs the bound settles and the gain of combination by addition all depend on how many
actions fall in different areas and how strongly those areas couple. Our areas come from the graph
alone, with few terminals and balanced sizes (Section~\ref{sec:results}); no electrical quantity enters
them. On 34 decompositions of IEEE~118 at $\tlf=1.4$, every greedy run stalls at an overload between
0.22 and 0.25 (OpenLoadFlow), in 2.5 to 11~s: the decomposition changes the time, hardly the result.
On IEEE~118 the bound settles few pairs (3 to 28\%), because on a small grid every outage is close to
every area; on PEGASE it settles 89\%. Since $\varepsilon_{ac}$ and $\rho(|K|)$ are computable from the
LODF before any search, a clustering could be built to minimize the cross-area couplings that the
search will meet, rather than the number of terminals: we expect it to raise both the share of pairs
settled and the number of areas that can be combined at once. Measuring the effect of the clustering
on the search, and building one that improves it, is the first direction this work opens.

\emph{Limits.} Voltages are checked a posteriori, not optimized. In AC the bound is first order and
serves as a screening rule; a guard of a fraction of a percent on the engine's ratings is needed where
a search drives a branch to its limit, and acceptance stays with the oracle. At $\tlf=1.2$ half of the
curable overload of PEGASE remains, and we cannot say how much of it topology could still remove. The
scale of the AC search is set by the coordinator on grids beyond 3\,000 buses: an intermediate level
between areas and coordinator would then be needed.

\section{Conclusion}

Topology actions are rank-one changes, and in the coordinates of those changes the effect of actions
in different areas superposes, with an interaction that a small spectral radius certifies and bounds.
This turns a decomposition of the grid into a search: areas explore their own actions exactly or on
frozen AC views, a coordinator combines the variants of several areas by addition, the bound decides
which (candidate, contingency) pairs need a solve, and an oracle accepts. On PEGASE in AC with bus
splits, the theorem makes the search 2.6 to 4.7 times faster at equal quality; on IEEE~118 it makes
more decompositions secure with half the work. The method reaches the best known DC topology of
IEEE~118 three orders of magnitude faster than our previous method, and computes AC \NOne\ with bus
splits several times faster than a Newton solver on grids up to 2\,848 buses.

\bibliographystyle{IEEEtran}
\bibliography{refs}
\end{document}